\documentclass[conference]{IEEEtran}
\usepackage{cite}
\usepackage{amsmath}
\usepackage{graphicx}
\usepackage{booktabs}
\usepackage{array}
\usepackage[hyphens]{url}
\usepackage{textcomp}

\begin{document}

\title{Quantum FinOps: A Working Definition and Capability Map from Quantum Execution Cost}

\author{\IEEEauthorblockN{Debojyoti Mahapatra}
\IEEEauthorblockA{Metropolia University of Applied Sciences\\
Helsinki, Finland\\
debojyotimahapatra@gmail.com}
\and
\IEEEauthorblockN{Debayan Bhattacharya}
\IEEEauthorblockA{{Aalto University}\\
{Espoo, Finland}\\
debayan.bhattacharya@aalto.fi}
\and
\IEEEauthorblockN{Erkki R\"{a}s\"{a}nen}
\IEEEauthorblockA{Metropolia University of Applied Sciences\\
Helsinki, Finland\\
Erkki.Rasanen@metropolia.fi}}

\maketitle

\begin{abstract}
Quantum computing resources are widely being used via cloud services with usage-based pricing models. Although the term \emph{Quantum FinOps} has emerged in industry literature, it lacks a formal academic definition, and the existing FinOps Framework does not explicitly address quantum computing. We propose a working definition of Quantum FinOps and examine the applicability of conventional cloud FinOps assumptions using billing records and measurement outcomes from 250 jobs executed on IBM's Fez, IQM's Garnet and Rigetti's Cepheus-1-108Q. All three billing models exhibited discrete increments with respect to execution time or shot count. On IBM's Fez, reported usage was consistent with circuit execution time combined with a fixed per-job overhead and rounded to whole seconds, with execution accounting for only 1.3--19\,\% of billed usage. Across the three services, the cost per shot for a 100-shot job was 13--20 times that of a 2,000-shot job. IBM's heuristic estimate differed by less than 3\,\% from the aggregate list-price valuation of USD~360, yet after rounding, accurately estimated the billed usage of only 25 of the 100 jobs. Under a simulated spending limit of USD~100, only the job-level billing model remained within the limit while utilizing more than 90\,\% of the budget. For circuits with known outputs, 1--9 shots were sufficient to obtain a correct computational result with a probability of at least 0.99 at the minimum charge per job. However, 48 of the 50 jobs on Rigetti's Cepheus-1-108Q returned measurement outcomes inconsistent with their intended circuits despite being quoted the expected charge. Based on these findings, we map 14 FinOps capabilities to quantum computing services, propose a provider-neutral billing record, examine its applicability using an Amazon Braket billing export, and identify open research problems.
\end{abstract}


\section{Introduction}

Quantum computers are offered as cloud services, with pricing based on quantum processing unit (QPU) time, tasks and shots, executed gates or credits~\cite{ibm_pricing,iqm_resonance,braket_pricing,ms_azure_pricing,oq_pricing}. The cost of the same workload can differ by several orders of magnitude across services. For a 10-qubit quantum Fourier transform with 500 shots, Teegarden et~al.\ reported a cost of USD~1.03 on IQM's Garnet and USD~2,289.86 on Quantinuum's H-series hardware~\cite{teegarden2026three}.

FinOps is an established practice for managing cloud expenditure. The FinOps Foundation defines it as ``an operational framework and cultural practice which maximizes the business value of technology,'' based on timely data and shared financial accountability among engineering, finance and business teams~\cite{finops_def}. The FinOps Framework has expanded beyond public cloud services to include SaaS, data centers, data cloud platforms and AI, which are listed as technology categories in its 2026 revision~\cite{finops_fw2026,finops_techcat}. However, quantum computing is not currently included.

The concept of Quantum FinOps has begun to emerge in industry literature. QuantFenix, which routes optimization jobs between classical and quantum backends under budget constraints, publishes articles on Quantum FinOps~\cite{quantfenix}; a trend review by the cloud provider AceCloud identifies it among the quantum computing trends of 2026~\cite{weitz2026acecloud}; and an article for Tech Show Madrid discusses the need to adapt FinOps to quantum computing pricing models~\cite{techshow2025}. Providers have also introduced financial controls, such as spending limits on Amazon Braket~\cite{braket_limits}, cost limits on IBM's pay-as-you-go plan~\cite{ibm_managecost} and a maximum cost per job on Quantinuum's Helios~\cite{quantinuum_costing}. These developments reflect emerging efforts towards the practice of \emph{Quantum FinOps}.

In this paper, we propose a working definition of Quantum FinOps and examine the applicability of conventional cloud FinOps assumptions to quantum computing services using billing records and measurement outcomes from 250 experimental jobs. The contributions of this paper are (i)~a working definition based on three units: the access route, the job and the useful result (Section~\ref{sec:definition}); (ii)~an empirical analysis of billing records and measurement outcomes, covering the proportion of billed usage attributable to execution, unit cost, forecasting under a spending limit, anomalies, and the cost and validity of results, together with the limitations of the empirical evidence (Section~\ref{sec:evidence}); (iii)~a proposed mapping of 14 FinOps capabilities to quantum computing services, supported by the corresponding evidence (Section~\ref{sec:map}); and (iv)~a provider-neutral billing record for quantum jobs, examined using the billing export of an Amazon Braket task (Section~\ref{sec:record}). 

\section{Background and Related Work}
\label{sec:background}

\subsection{FinOps Framework}

FinOps originated from the management of public cloud expenditure, and one of its six principles is to take advantage of the variable cost model of the cloud~\cite{storment2023cloudfinops,finops_framework}. The FinOps Framework organizes the practice into four domains (understand usage and cost, quantify business value, optimize usage and cost, and manage the FinOps practice), comprising 22 capabilities, such as Allocation, Forecasting and Rate Optimization~\cite{finops_framework}. The 2026 revision distinguishes between technology categories, which represent the types of technology to which FinOps is applied, and scopes, which define the business purpose of a segment of expenditure. The revision also renames several capabilities; for example, Workload Optimization was renamed Usage Optimization~\cite{finops_fw2026}.

\subsection{Quantum Cloud Economics}

Quantum cloud service providers charge per task and shot (Amazon Braket, Open Quantum), per second of QPU time (IBM, IQM Resonance), per gate and shot (IonQ on Azure Quantum), or through hardware credits calculated from operation counts (Quantinuum)~\cite{braket_pricing,oq_pricing,ibm_pricing,iqm_resonance,ms_azure_pricing}. Access is available through on-demand, reservation and subscription plans, as well as free allowances. Pricing is associated with the access route, defined by the service, device and access plan, rather than solely with the quantum hardware~\cite{shinde2026qfc,mahapatra2026thesis}.

Shinde and Szefer proposed fidelity per cost as a metric for comparing devices across different billing models~\cite{shinde2026qfc}; Teegarden et~al.\ reported three months of user-side measurements, including cost~\cite{teegarden2026three}; Kaewpuang et~al.\ investigated qubit allocation between reserved and on-demand plans under uncertain demand~\cite{kaewpuang2023stochastic}; and Szefer demonstrated that reset operations can be used to execute circuits without incurring charges~\cite{szefer2025reset}. The replication package of a thesis investigating pricing incomparability includes an expenditure ledger reconciled against a provider invoice~\cite{pattuvathi2026qcost}. Existing brokers and schedulers estimate job costs based on execution time estimates and pricing rates~\cite{bisicchia2026broker,phan2026qrlq,appel2026scheduling}. Machine learning techniques have also been applied to QPU execution time prediction~\cite{xing2025qpu,ma2026execution}, while pre-execution cost forecasting has been identified as an open challenge in service-oriented quantum computing~\cite{garciaalonso2025soq}. A book on Quantum Ops discusses the relationship between quantum computing and IT operations~\cite{rana2026quantumops}. To the best of our knowledge, none of the aforementioned studies on quantum computing costs explicitly adopts the FinOps Framework.

\section{Quantum FinOps}
\label{sec:definition}

\begin{quote}
\itshape Quantum FinOps is \emph{FinOps} applied to quantum computing services: a practice in which those responsible for executing quantum workloads and managing their costs collaboratively estimate the cost of each job before submission, record its resource consumption and billed usage in a common format to enable billing reconciliation, and make decisions regarding the use of quantum computing resources based on the cost and value of the results.
\end{quote}

The definition is based on three fundamental units, each of which differs from its counterpart in conventional cloud FinOps.

\textit{The access route is the unit of pricing.} Access to the same quantum device can be priced differently across services: IQM's Garnet is billed per QPU second on IQM Resonance and per task and shot on Amazon Braket, while Rigetti's Cepheus-1-108Q is billed per task and shot on Braket and Open Quantum but by execution time on Azure Quantum and Rigetti's own service~\cite{mahapatra2026thesis,shinde2026qfc}. A billing record must therefore identify the service, device and access plan.

\textit{The job is the unit of control.} The billing rule for each job incorporates an overhead or a task fee and may include rounding to a billing increment or a minimum charge~\cite{mahapatra2026thesis,azure_jobcosts}. Providers also implement financial controls at the job level. Braket deducts the estimated cost of each task from the spending limit upon task creation and rejects tasks that would exceed it~\cite{braket_limits}; Helios jobs require a specified maximum cost~\cite{quantinuum_costing}; Open Quantum provides a cost estimate before submission~\cite{oq_credits}; and IBM terminates running jobs within an instance when its reported usage exceeds the cost limit and bills for the usage incurred~\cite{ibm_managecost}. Aggregate cost data may not be available in time to support such decisions. In 2023, AWS reported that its budget data were updated every 8 to 12 hours, during which a hybrid quantum workload could submit multiple tasks~\cite{stern2023costcontrol}.

\textit{The useful result is the unit of value.} A quantum job returns measurement samples whose statistical precision depends on the number of shots and whose quality is affected by device errors. The relevant consideration is therefore the cost of obtaining a result that satisfies the requirements of the workload. This connects Quantum FinOps to metrics such as fidelity per cost~\cite{shinde2026qfc}.

The definition covers QPU access across all access plans, including free allowances, as well as simulators and classical computing instances billed in conjunction with quantum jobs. The acquisition of on-premises quantum hardware is excluded, as it aligns more closely with the data center technology category. Within this scope, we retain the existing FinOps principles and lifecycle, although their applicability in practice remains to be evaluated. We identify five distinguishing characteristics of Quantum FinOps: discrepancies between resource consumption and billed quantities for short jobs, the impact of billing increments on unit cost, heterogeneity in billing units, currencies and records across access routes, the need for job-level forecasting accuracy, and the probabilistic nature of computational value. Section~\ref{sec:evidence} examines these characteristics, with the last evaluated using circuits with known outputs.

\begin{figure*}[t]
  \centering
  \includegraphics[width=\textwidth]{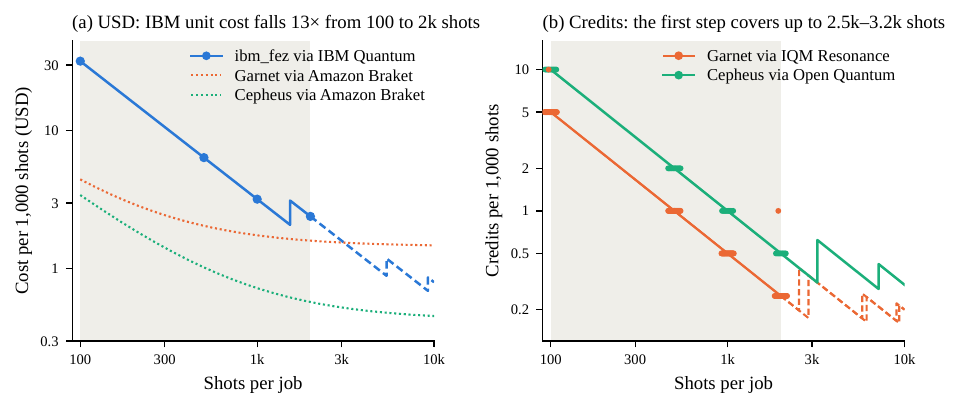}
  \caption{Cost per 1,000 shots as a function of shots per job, (a)~in USD at list price and (b)~in credits. Dots represent individual jobs: each IBM's Fez dot represents 25 jobs with the same billed usage, IQM's Garnet includes all 100 jobs evaluated under its billing rule, and Rigetti's Cepheus-1-108Q includes the 40 recorded credit deductions. Solid lines represent the measured billing rules within the experimental range of 100 to 2,000 shots (shaded region), dashed lines represent extrapolations of the execution time models, and dotted lines represent Amazon Braket's published tariffs for the same devices. One 100-shot Rigetti's Cepheus-1-108Q task executed through Braket was billed according to this tariff (Section~\ref{sec:record}). The IBM's Fez line uses $o=1.601$\,s and the median compiled depth of 39; the available data locate the first billing threshold only between 1,000 and 2,000 shots. The IQM's Garnet lines correspond to circuits of 5 and 15 qubits.}
  \label{fig:unit}
\end{figure*}

\section{Empirical Analysis}
\label{sec:evidence}

Our analysis is based on 250 single-circuit jobs from~\cite{mahapatra2026thesis,mahapatra2026data}, covering five benchmark families from MQT Bench~\cite{quetschlich2023mqtbench}. The circuits range from 5 to 15 qubits and were executed with 100, 500, 1,000 or 2,000 shots. The dataset comprises 100 jobs each on IBM's Fez (IBM Quantum Platform, Open Plan) and IQM's Garnet (IQM Resonance, free credits), and 50 jobs on Rigetti's Cepheus-1-108Q (Open Quantum, Public Compute).

The billing rules derived from these jobs differ across the three access routes. On IBM's Fez, the billed usage is consistent with $\lceil o+T\rceil$\,s at USD~1.60 per second, where $T$ denotes the execution time recorded for the job and $o$ represents a fixed overhead. On IQM's Garnet, the billing rule is $\lceil T\rceil$\,s at 0.50 credits per second, based on two billing dashboard records. For Rigetti's Cepheus-1-108Q, the rule $\lceil 0.18+0.000255\,N\rceil$ credits, where $N$ denotes the number of shots, reproduced 49 quotes and 40 credit deductions~\cite{mahapatra2026thesis}.

IBM reports an overhead of approximately 2\,s per sub-job for loading the job into the quantum control electronics but does not specify how usage is rounded~\cite{ibm_estimate}. The observed billed usage is consistent with an overhead of $1.48<o\le1.72$\,s when rounding up, or $1.98\le o<2.22$\,s when rounding to the nearest second. Both rounding conventions reproduce the observed billed usage. For the subsequent analysis, we adopt rounding up with $o=1.601$\,s, approximately the midpoint of the first range. Since each bill is proportional to its corresponding price, the relative proportions, cost ratios and number of exact billing predictions reported below are independent of the price.

The following analyses apply these inferred billing rules to the recorded job data and, in Section~\ref{sec:value}, to the measurement outcomes. All reported results can be reproduced using the script released with the dataset~\cite{mahapatra2026data}. The proportions of billed usage attributable to execution reported in Section~\ref{sec:share}, the 25 and 53 exact billing predictions in Table~\ref{tab:budget}, and the two anomalous IQM's Garnet jobs discussed in Section~\ref{sec:anomaly}.

\textit{Identification of billing rules.} On IBM's Fez, the 75 jobs with up to 1,000 shots were billed for 2\,s, while the 25 jobs with 2,000 shots were billed for 3\,s. Although the rule $\lceil o+T\rceil$ reproduces the billed usage of all 100 jobs, a simpler rule based solely on shot count produces the same results. The available data therefore support the inferred billing rule but do not uniquely establish it. Additional jobs with shot counts between 1,000 and 2,000 or above 2,000 would help distinguish between these rules. Similarly, all recorded Open Quantum deductions amounted to 1 credit, meaning that any rule producing a charge of 1 credit for up to 2,000 shots would explain the observations. However, all 40 recorded deductions matched their respective quotes. For IQM's Garnet, the inferred billing rule is supported by only two billing dashboard records.

\subsection{Billing Overhead and Rounding}
\label{sec:share}

The proportion of billed usage attributable to circuit execution varies considerably with the number of shots. On IBM's Fez, execution time accounted for only 1.3 to 1.4\,\% of the billed usage for jobs with 100 shots. This proportion increased to 6.5 to 7.0\,\% at 500 shots, 12.9 to 14.1\,\% at 1,000 shots, and 17.2 to 18.8\,\% at 2,000 shots. Since IBM reports usage in whole seconds, the overhead cannot be distinguished from the reported usage without the separately recorded execution time.

A similar pattern was observed on IQM's Garnet, where the median proportion of billed time attributable to execution increased from 20\,\% at 100 shots to 78\,\% at 2,000 shots. On Open Quantum, the tariff amount before rounding accounted for 21 to 69\,\% of the credit charged, resulting in a charge between 1.45 and 4.87 times the unrounded amount.

While rounding to the next second has a negligible financial impact on a virtual machine running for several hours, its impact on short quantum jobs is substantial. For example, a 100-shot job on IBM's Fez required approximately 26\,ms of execution time, yet its billed usage was largely determined by overhead and rounding. Reporting the proportion of billed usage attributable to execution is therefore relevant to understanding resource consumption and cost efficiency in quantum computing services.

\subsection{Unit Cost and Billing Increments}
\label{sec:unit}

Fig.~\ref{fig:unit} illustrates how the cost per 1,000 shots changes with the number of shots per job. Across all three access routes, jobs with higher shot counts had substantially lower unit costs. On IBM's Fez, increasing the shot count from 100 to 2,000 reduced the cost per 1,000 shots from USD~32.00 to USD~2.40, a factor of 13.3. Over the same range, the cost decreased from 5.00 to 0.25 credits on IQM's Garnet and from 10.00 to 0.50 credits on Open Quantum, a factor of 20 on both routes. In comparison, Amazon Braket's continuous tariffs for the same two devices yield reductions by factors of 2.8 and 6.0~\cite{braket_pricing}.

These differences arise from the billing increments applied by each access route. Increasing the number of shots within the same billing increment does not incur an additional charge. For IQM's Garnet, the fitted execution time model remains below one second up to approximately 2,500 shots for 15-qubit circuits and 2,900 shots for 5-qubit circuits. Similarly, the inferred Open Quantum billing rule allows up to 3,215 shots within a single credit. On IBM's Fez, jobs with up to 1,000 shots were billed for 2\,s, whereas those with 2,000 shots were billed for 3\,s. The exact shot count at which this billing threshold occurs remains uncertain due to the uncertainty in the overhead.

Since the standard error of an estimated outcome probability decreases in proportion to the inverse square root of the number of shots, a 2,500-shot IQM's Garnet job would achieve one fifth of the standard error of a 100-shot job for the same charge of 0.50 credits, provided that the fitted model remains valid beyond the experimental range of 2,000 shots. Unit economics for quantum jobs must therefore account for both the access route and the number of shots. From a usage optimization perspective, this involves selecting shot counts that make effective use of a billing increment without unnecessarily exceeding the next one.

\begin{table}[t]
  \caption{Cost Forecasts for the 100 IBM's Fez Jobs at USD~1.60 per Second}
  \label{tab:budget}
  \centering
  \footnotesize
  \setlength{\tabcolsep}{3.5pt}
  \begin{tabular}{@{}lrrrr@{}}
    \toprule
    Method & Total & Error & $\sum|$job error$|$ & Exact \\
           & (USD) &       & (USD)               & matches \\
    \midrule
    Reported usage (valuation)  & 360.00 &          &        & 100 \\
    Execution time $\times$ price &  37.72 & $-$89.5\,\% & 322.28 & -- \\
    IBM heuristic estimate  & 370.40 & $+$2.9\,\%  &  34.40 & -- \\
    \quad rounded up per job    & 480.00 & $+$33.3\,\% & 120.00 &  25 \\
    IBM usage estimate          & 337.94 & $-$6.1\,\%  & 120.11 & -- \\
    \quad rounded up per job    & 436.80 & $+$21.3\,\% & 105.60 &  53 \\
    Time + billing model\textsuperscript{a} & 360.00 & 0 & 0 & 100 \\
    \bottomrule
  \end{tabular}
  \par\smallskip
  \parbox{\columnwidth}{\scriptsize The heuristic estimate is $2+0.00035\,N$\,s and the usage estimate is the value returned by IBM's service for each job~\cite{ibm_estimate}; unrounded values do not represent billed usage. \textsuperscript{a}$T=N(a+b\,D)$ with compiled depth $D$, fitted for each circuit using the jobs of the other 24 ($a\approx258$\,\textmu s, $b\approx0.030$\,\textmu s), and billed as $\lceil o+T\rceil$\,s with $o$ re-estimated in the same manner (1.601 to 1.603\,s).}
\end{table}

\subsection{Cost Forecasting and Budgeting}
\label{sec:forecast}

Table~\ref{tab:budget} compares six approaches to forecasting the cost of the 100 IBM's Fez jobs. Estimating cost by multiplying execution time by the list price, an approach adopted by some brokers and schedulers~\cite{bisicchia2026broker,phan2026qrlq}, resulted in an estimate of USD~37.72, compared with a list-price valuation of USD~360 for the reported usage. This substantial underestimation illustrates the limitations of cost models that do not account for overhead and rounding.

Although IBM's heuristic estimate differed by less than 3\,\% from the aggregate valuation, rounding the estimate to whole seconds resulted in only 25 exact billing predictions and a total estimated cost of USD~480. Similarly, IBM's per-job usage estimate differed by approximately 6\,\% from the aggregate valuation, but the sum of absolute errors across individual jobs amounted to USD~120.11, approximately one third of the total valuation. After rounding up, the estimate matched the billed usage of 53 jobs and yielded a total of USD~436.80.

In contrast, combining the execution time model with the inferred billing rule reproduced the billed usage of all 100 jobs, with each circuit excluded from the data used to fit its model. The maximum execution time prediction error was 2\,ms, considerably smaller than the minimum distance of 118\,ms to the next billing threshold. However, since a rule based solely on shot count also reproduces the observed billed usage, this finding demonstrates the feasibility of accurate job-level forecasting within the dataset rather than establishing the underlying billing rule. On IQM's Garnet, multiplying execution time by the price similarly underestimated the cost, yielding 24.15 credits compared with 52.00 credits under the inferred billing rule.

The distinction between aggregate and job-level forecasting accuracy is particularly relevant to financial controls that operate at the job level. Amazon Braket can deduct an exact cost estimate upon task creation because its tariff depends only on the number of tasks and shots~\cite{braket_limits}. To examine the implications of forecasting accuracy for budgeting, we simulated the submission of the 100 IBM's Fez jobs in their original submission order under a simulated spending limit of USD~100. The estimated cost of each job was deducted upon submission, and jobs whose estimated cost exceeded the remaining budget were rejected.

When cost was estimated using execution time multiplied by the price, all 100 jobs were accepted, resulting in a list-price valuation of USD~360. IBM's unrounded usage estimate accepted 32 jobs, exceeding the spending limit with a valuation of USD~113.60. Although the rounded usage estimate and the rounded heuristic estimate remained within the limit, they accepted only 23 and 20 jobs, leaving 18 and 28\,\% of the budget unused, respectively. The execution time model combined with the inferred billing rule accepted 28 jobs with a total valuation of USD~99.20, achieving the highest budget utilization without exceeding the limit.

These results demonstrate that job-level forecasting accuracy affects both compliance with spending limits and effective budget utilization. The same consideration applies to free allowances expressed in billing units. The 100 IBM's Fez jobs consumed 225\,s, corresponding to 37.5\,\% of the Open Plan's ten-minute allowance per 28 days~\cite{ibm_plans}.

\subsection{Billing Anomaly Detection}
\label{sec:anomaly}

Two IQM's Garnet jobs, both executing GHZ circuits, recorded substantially longer execution times than predicted by the fitted model. While the expected execution time was below one second, the two jobs recorded execution times of 3.94 and 1.38\,s. Under the inferred billing rule, their respective charges were 2.00 and 1.00 credits, compared with the expected charge of 0.50 credits per job.

Together, these deviations accounted for an additional 2.00 credits, representing 3.8\,\% of the estimated total of 52.00 credits across the 100 jobs. Such anomalies may be difficult to identify from aggregate cost records but can be detected by comparing the observed and predicted billing quantities for each job. The first job had a queue time of 1.75~hours, whereas the second had a queue time of only 0.3\,s, suggesting that queueing alone does not explain the deviations. On IBM's Fez, the reported usage of all 100 jobs was consistent with the inferred billing rule, while on Open Quantum, all recorded credit deductions matched their respective quotes. Nevertheless, billing consistency does not necessarily indicate that a job produced a useful result (Section~\ref{sec:value}).

Billing reconciliation also requires records of failed, canceled and rejected jobs, as their financial treatment differs across providers. IBM reports no usage for jobs that fail due to system errors, although user-induced failures and cancellations may still incur usage~\cite{ibm_estimate}. Rigetti's own service does not charge for failed or pre-empted executions~\cite{rigetti_qcs}, while Open Quantum refunds credits for failed and canceled jobs~\cite{oq_credits}. Shinde and Szefer also observed a failed IQM's Garnet submission for which billable runtime was reported~\cite{shinde2026qfc}. In our dataset, IQM Resonance rejected 49 submissions that were subsequently resubmitted; however, whether these submissions incurred charges was not examined~\cite{mahapatra2026thesis}.

\subsection{Billing Data Heterogeneity}
\label{sec:records}

The three access routes differ in both the billing information they provide and how this information is recorded. Job records on IBM's Fez include reported usage in whole seconds, circuit execution time and IBM's usage estimate. IQM Resonance reports the billed time and cost of individual jobs through its dashboard, from which we obtained records for two jobs. Open Quantum provides a quote before submission and records the credits deducted upon execution~\cite{mahapatra2026thesis}.

Amazon Braket's task console does not report individual task costs~\cite{teegarden2026three}, and the cost of our Braket task became available only through the account's billing export several hours later (Section~\ref{sec:record}). Azure Quantum reports consumed and billed quantities at the job level for providers that support this functionality. For IonQ, the billed quantity may exceed the consumed quantity due to a minimum charge of USD~1 per job~\cite{azure_jobcosts}.

These differences extend to the billing units themselves, which include USD per second, credits per second, credits per task and shot, gate-shots and hardware credits. The variation in both billing units and the availability of job-level information motivates the need for a common billing record across access routes.

\subsection{Cost and Computational Value}
\label{sec:value}

To examine the relationship between cost and computational value, we consider the five Bernstein--Vazirani (BV) and five Deutsch--Jozsa (DJ) circuits for which the expected outputs are known. For the BV circuits, we identify the hidden string as the most frequent measurement outcome, which was consistent across both devices. For the DJ circuits, the expected result is that the function is balanced.

By pooling the measurement outcomes of the four jobs associated with each circuit, we estimate the number of shots required to obtain a correct computational result with a probability of at least 0.99 using majority voting. For the BV circuits, this required 3 to 7 shots on IBM's Fez and 5 to 9 shots on IQM's Garnet, while the DJ circuits required only 1 to 3 shots. The variation in success rates across the four jobs of each circuit was consistent with shot noise ($\chi^2$ tests on the 14 testable circuit--device pairs, smallest $p=0.17$).

At 100 shots, the execution times of these circuits did not exceed 26\,ms on IBM's Fez or 227\,ms on IQM's Garnet. Under the inferred billing rules, jobs with nine or fewer shots would therefore remain within the minimum billing increment: 2\,s, valued at USD~3.20, on IBM's Fez and 1\,s, corresponding to 0.50 credits, on IQM's Garnet. In comparison, the four jobs executed per circuit had a combined cost of USD~14.40 at list price and 2.00 credits, respectively. For these circuits, the cost of obtaining a correct computational result is determined primarily by the number of submitted jobs rather than the number of shots required.

The Rigetti's Cepheus-1-108Q results illustrate the distinction between billing consistency and computational value. Of the 50 jobs, 48 were submitted using the \texttt{prepare\_job} and \texttt{create\_job} calls of the Open Quantum client and returned measurement outcomes inconsistent with their intended circuits. The all-zero outcome accounted for 55 to 95\,\% of their shots, whereas an ideal device would produce this outcome with a probability of 50\,\% for GHZ circuits and at most 3\,\% for the remaining circuits. Furthermore, none of the GHZ jobs returned the all-ones outcome. A statistical model of idle qubits, each measured as 1 with a probability of approximately 3\,\%, reproduced the observed proportion of all-zero outcomes with a mean error of 0.045.

In contrast, the two jobs submitted using \texttt{backend.run} returned measurement outcomes that depended on their intended circuits. However, we have not established whether the unexpected outcomes resulted from our use of the lower-level API calls or from their implementation.

All 48 jobs were quoted a cost of 1 credit, and the 39 recorded deductions matched their respective quotes. Since all jobs were recorded as completed, none qualified for the refund provided by Open Quantum for failed or canceled jobs~\cite{oq_credits}. Thus, although the recorded charges were consistent with the quoted costs, the measurement outcomes did not provide the intended computational value.

The jobs were submitted in five successive groups, with the results of the first submission group available before the second group was submitted. Validating these initial outcomes against expected outputs, or executing a validation job with a known expected output before submitting the remaining workloads, could have prevented the consumption of 39 credits in the subsequent submission groups. This finding highlights a limitation of billing reconciliation: it can identify discrepancies in charges but cannot independently establish whether the results justify the resources consumed.

\section{Capability Map}
\label{sec:map}

\begin{table}[t]
  \caption{FinOps Capabilities and Their Practice for Quantum Services}
  \label{tab:map}
  \centering
  \footnotesize
  \setlength{\tabcolsep}{3pt}
  \begin{tabular}{@{}>{\raggedright\arraybackslash}p{0.30\columnwidth}
                  >{\raggedright\arraybackslash}p{0.43\columnwidth}
                  >{\raggedright\arraybackslash}p{0.21\columnwidth}@{}}
    \toprule
    Capability & Practice for quantum services & Evidence \\
    \midrule
    \multicolumn{3}{@{}l}{\textit{Understand usage and cost}} \\
    Data Ingestion & Job-level usage, charges and cost estimates per access route
      & \ref{sec:records} \\
    Allocation & Job metadata for project and experiment allocation & proposed \\
    Reporting \& Analytics & Consumed vs.\ billed quantity; execution proportion
      & \ref{sec:share} \\
    Anomaly Management & Observed vs.\ predicted charge; observed vs.\ expected output & \ref{sec:anomaly}, \ref{sec:value} \\
    \multicolumn{3}{@{}l}{\textit{Quantify business value}} \\
    Planning \& Estimating & Pre-execution cost prediction
      & \ref{sec:forecast} \\
    Forecasting & Aggregation of job-level cost predictions
      & \ref{sec:forecast} \\
    Budgeting & Limits and allowances in billing units & \ref{sec:forecast} \\
    KPIs \& Benchmarking & Access-route comparison for a common workload
      & \ref{sec:unit}, \cite{shinde2026qfc} \\
    Unit Economics & Cost per 1,000 shots; per correct result
      & \ref{sec:unit}, \ref{sec:value} \\
    \multicolumn{3}{@{}l}{\textit{Optimize usage and cost}} \\
    Usage Optimization & Shot-count optimization; multiple circuits per job & \ref{sec:unit}, \cite{faryad2026qnn} \\
    Rate Optimization & Plan: pay-as-you-go, reserved or free
      & \cite{kaewpuang2023stochastic,ibm_pricing} \\
    Architecting \& Workload Placement & Access-route selection based on cost and result quality
      & \ref{sec:unit}, \cite{appel2026scheduling} \\
    \multicolumn{3}{@{}l}{\textit{Manage the FinOps practice}} \\
    Governance, Policy \& Risk & Job-level cost limits and estimates
      & \cite{braket_limits,ibm_managecost,quantinuum_costing} \\
    Invoicing \& Chargeback & Credits, refunds and failed jobs
      & \ref{sec:anomaly} \\
    \bottomrule
  \end{tabular}
  \par\smallskip
  \parbox{\columnwidth}{\scriptsize Capability names of the FinOps Framework
    2026~\cite{finops_fw2026}. Evidence: subsection of Section~\ref{sec:evidence}
    or source.}
\end{table}

Table~\ref{tab:map} maps 14 of the 22 capabilities of the FinOps Framework~\cite{finops_framework} to quantum computing services based on the five distinguishing characteristics identified in Section~\ref{sec:definition}. The empirical analysis informs ten of these capabilities. Rate optimization and governance are supported by provider documentation and related work, invoicing by the refund policies discussed in Section~\ref{sec:anomaly}, and allocation by our proposed approach. The remaining eight capabilities, including FinOps Practice Operations, are excluded because they are not addressed by the empirical evidence.

\section{A Billing Record for Quantum Jobs}
\label{sec:record}

\begin{table*}[t]
  \caption{The Billing Record for One Configuration on Three Routes and for
    the Amazon Braket Task}
  \label{tab:record}
  \centering
  \footnotesize
  \setlength{\tabcolsep}{6pt}
  \begin{tabular}{@{}lcccc@{}}
    \toprule
    Field & \shortstack{IBM's Fez\\(IBM)} & \shortstack{IQM's Garnet\\(IQM Resonance)} & \shortstack{Rigetti's Cepheus-1-108Q\\(Open Quantum)}
      & \shortstack{Rigetti's Cepheus-1-108Q\\(Amazon Braket)} \\
    \midrule
    \multicolumn{5}{@{}l}{\textit{Route}} \\
    Service provider / device operator & IBM / IBM & IQM / IQM
      & Open Quantum / Rigetti & AWS / Rigetti\textsuperscript{c} \\
    Plan                & Open Plan & free credits & Public Compute & on demand \\
    \multicolumn{5}{@{}l}{\textit{Job and consumption}} \\
    Circuit, shots      & QFT, 15 qubits, 1,000 & QFT, 15 qubits, 1,000
      & QFT, 15 qubits, 1,000 & GHZ, 3 qubits, 100 \\
    QPU execution time  & 0.281\,s & 0.791\,s & -- & -- \\
    Reported usage quantity    & 2\,s\textsuperscript{a} & 0.791\,s & 1,000 shots
      & 1 task, 100 shots \\
    \multicolumn{5}{@{}l}{\textit{Billing}} \\
    Billed quantity     & 2\,s & 1\,s & 1 credit & 1 task, 100 shots \\
    Billing rule        & $\lceil o+T\rceil$\,s at USD~1.60
      & $\lceil T\rceil$\,s at 0.50 credits & $\lceil 0.18+0.000255N\rceil$ credits
      & USD $0.30+0.000425N$ \\
    Cost at list price  & USD~3.20 & 0.50 credits & 1 credit & USD~0.3425 \\
    Amount paid         & 0 & 0 & 0 & 0 (promotional credits) \\
    \multicolumn{5}{@{}l}{\textit{Control}} \\
    Estimate or quote   & 6.63\,s & -- & 1 credit & -- \\
    Margin to next threshold & 0.118\,s\textsuperscript{b} & 0.209\,s
      & 2,215 shots & not applicable \\
    \bottomrule
  \end{tabular}
  \par\smallskip
  \parbox{\textwidth}{\scriptsize The jobs ran on a free
    plan, free credits or promotional credits. \textsuperscript{a}Reported
    usage, in whole seconds. \textsuperscript{b}With $o=1.601$\,s; the
    smallest margin of the 100 IBM's Fez jobs. \textsuperscript{c}In the CUR~2.0
    export; FOCUS~1.2 gives Rigetti only within the usage category name and description. Braket export: AWS CUR~2.0 and FOCUS~1.2 for 6~December
    2026, with rows per task, usage category and hour.}
\end{table*}

Section~\ref{sec:records} identifies differences in the billing information available across access routes. We propose a provider-neutral billing record with one entry per job, organized into five groups of fields:

\begin{itemize}\raggedright
  \item route: service provider, device operator, device and plan;
  \item job: job identifier, number of circuits, shots, submission and end
    times, and queue time;
  \item consumption: QPU execution time and the resource usage quantity recorded by the provider;
  \item billing: billed quantity, billing rule (overhead or task fee, increment,
    rounding and minimum), price and currency or credit unit, cost at list
    price, amount paid, and credits or allowance used;
  \item control: pre-execution cost estimate or quote, and the margin to the next billing threshold, in seconds or shots.
\end{itemize}
Table~\ref{tab:record} presents the proposed record for a common circuit configuration across three access routes. It illustrates the findings of Section~\ref{sec:evidence}: IBM's usage estimate of 6.63\,s for a job billed for 2\,s, the margin of 0.118\,s before a 50\,\% increase in the billed usage of the IBM's Fez job, and the additional 2,215 shots that could be executed on Open Quantum within the same billing increment. Because Open Quantum rounds the combined task fee and shot-based charge, the billed amount cannot be represented as the sum of independently billed task and shot components. The proposed record therefore retains the total credit charge and the corresponding billing rule.

The proposed record can be represented using custom columns, prefixed \texttt{x\_}, in FOCUS,
the FinOps Foundation's specification for billing data~\cite{focus14}. None
of the properties that FOCUS~1.4 defines for SKU price details describes a
billing increment, a minimum charge or a per-task fee, so the billing rule
could be represented in a custom column~\cite{focus14}.

\textit{Evaluation using third-party provider billing data.} To examine the applicability of the proposed billing record, we executed a 100-shot GHZ circuit on three qubits of Rigetti's Cepheus-1-108Q through Amazon Braket. We also executed the same circuit and a Bell circuit on Braket's SV1 simulator and analyzed the AWS Cost and Usage Report (CUR~2.0) and FOCUS~1.2 billing exports~\cite{mahapatra2026data}. The last column of Table~\ref{tab:record} presents the record for the QPU task. The task result provides the device, shot count and execution-related timestamps, while the billing exports provide the access plan, billed quantities, pricing rates and credits. Each task is associated with billing entries identified by its Amazon Resource Name (ARN), allowing the billing data to be correlated with the task result. The QPU charge comprises two entries: a task fee of USD~0.30 and 100 shots priced at USD~0.000425 per shot, consistent with the published tariff~\cite{braket_pricing}. Unlike Open Quantum's billing rule for the same device, the total charge is the sum of these components without rounding. The CUR export identifies the device and Rigetti as its operator in separate fields, whereas the FOCUS export identifies AWS as the provider and includes Rigetti only in the usage category names and descriptions. Each SV1 task had an execution time of 2\,ms and a reported usage of 3\,s, corresponding to the minimum billable duration per simulation~\cite{braket_pricing}. The export reports this 3\,s duration as the consumed quantity. Promotional credits were recorded as separate entries without the task ARN. Neither the billing exports nor the task result provided QPU execution time, queue time or a pre-execution cost estimate.

\section{Open Problems}
\label{sec:open}

\textit{Result evaluation without known outputs.} Section~\ref{sec:value} examined the cost of obtaining a correct computational result for circuits with known outputs. For workloads without known reference outputs, alternative metrics such as fidelity per cost~\cite{shinde2026qfc} or cost per result at a specified statistical precision are required. Executing a low-cost validation circuit before subsequent workload submissions may help identify invalid outputs and avoid unnecessary resource consumption.

\textit{Circuit batching, sessions and reservations.} Our experiments were restricted to single-circuit jobs. IBM specifies an overhead per sub-job rather than per circuit~\cite{ibm_estimate}. On IBM's Fez, Faryad and Alomairy fitted the reported usage duration of 306 jobs using approximately 2.0\,s per job, 0.27\,ms per shot and 0.5\,ms per circuit parameter set. At approximately 22,000 shots, jobs containing 2,336 and 128 parameter sets had reported usage durations of 9\,s and 8\,s, respectively~\cite{faryad2026qnn}. Ravi et al.\ observed that queue time per circuit generally decreased when multiple circuits were executed within a single job, since queueing occurs at the job level~\cite{ravi2021cloud}. For access routes with fixed per-job overheads or fees, circuit batching therefore represents a potential usage optimization strategy that remains unevaluated in our study. Session usage is based on the active session duration~\cite{ibm_estimate}, while reserved access incurs charges regardless of job execution~\cite{rigetti_qcs}.

\textit{Evolution of billing rules.} Empirically inferred billing rules require reassessment when providers modify their pricing or billing policies. Additional experiments with shot counts or execution durations near the observed billing thresholds could help distinguish between candidate billing rules. Explicit documentation of rounding increments and overheads, or binding cost quotes as provided by Open Quantum, could reduce the need for such experiments.

\textit{Standardization and practitioner evaluation.} Introducing quantum computing as a technology category in the FinOps Framework and adopting a common billing record, as proposed in Section~\ref{sec:record}, could support the integration of quantum computing expenditure into existing FinOps tools. Further evaluation of the proposed record should include additional tasks, devices and third-party service providers. The capability map also requires evaluation with organizations executing paid quantum workloads.

\section{Threats to Validity}
\label{sec:limits}

\textit{Construct validity.} Monetary costs are list-price valuations of jobs executed under free access plans. This does not affect the reported relative proportions, cost ratios or counts of exact billing predictions. Computational value was evaluated only in terms of the probability of obtaining a correct result for circuits with known outputs, using majority voting as the decoding method.

\textit{Internal validity.} The billed usage on IBM's Fez and Open Quantum took only two distinct values and one distinct value, respectively. Consequently, the inferred billing rules are consistent with the observations but cannot be uniquely identified from the available data. The IQM's Garnet billing rule is supported by two billing dashboard records, and the Open Quantum tariff was verified using the provider's pricing calculator two months after execution. The cause of the unexpected Rigetti's Cepheus-1-108Q measurement outcomes remains undetermined. The spending-limit analysis simulates job-level financial control using recorded job data.

\textit{External validity.} The empirical evidence is limited to one backend per service and single-circuit jobs of up to 15 qubits and 2,000 shots. Each configuration was executed once under free access plans within one or two days per access route. The Amazon Braket evaluation is limited to one QPU task and two simulator tasks within a single account and one day of billing exports. Additional statements concerning Braket, Azure Quantum, Helios and Rigetti's service are based on provider documentation and related work. The literature search was restricted to indexed sources and may have excluded presentations and paywalled book chapters. The proposed capability map has not yet been evaluated with practitioners.

\section{Conclusion}
\label{sec:conclusion}

Quantum FinOps applies FinOps to quantum computing services, with the access route as the unit of pricing, the job as the unit of control and the useful result as the unit of value. The empirical analysis across three services demonstrates the importance of job-level cost management. Overhead and rounding accounted for most of the billed usage of short jobs, and unit costs varied with billing increments. Although a heuristic estimate differed by less than 3\,\% from the aggregate list-price valuation, it accurately predicted the billed usage of only one quarter of the jobs after rounding. Under the simulated spending limit, only the execution time model combined with the inferred billing rule remained within the limit while utilizing more than 90\,\% of the budget.

The measurement outcomes further demonstrate that billing consistency alone is insufficient to establish computational value. For circuits with known outputs, the estimated cost of obtaining a correct result corresponded to the minimum charge per job. Of the 48 Rigetti's Cepheus-1-108Q jobs that returned unexpected measurement outcomes, all 39 recorded credit deductions matched their respective quotes. Such discrepancies in computational results can be identified through output validation but not through billing reconciliation alone. We propose a mapping of 14 FinOps capabilities and a provider-neutral billing record for quantum jobs. The capability map requires further practitioner evaluation. The Amazon Braket billing export provided task-level charges but did not include QPU execution time, queue time or pre-execution cost estimates. Evaluating the computational value of workloads without known reference outputs remains an open research problem.

\section*{Data Availability}
The records of the 250 jobs executed on IBM's Fez, IQM's Garnet and Rigetti's Cepheus-1-108Q, their
measurement counts, the source data exports, the results of
the three Amazon Braket tasks, the Braket billing entries in the AWS exports and
the analysis script used to reproduce the results of Section~\ref{sec:evidence} are
available at \url{https://github.com/dmahapatra/quantum_runs_arxiv} under
the CC~BY~4.0 license~\cite{mahapatra2026data}. Account and credit
identifiers and a local folder path were replaced by placeholders; all other
values are as recorded.


\bibliographystyle{IEEEtran}
\bibliography{paper}

\end{document}